\documentclass[a4paper,fleqn]{cas-sc}

\usepackage[numbers]{natbib}
\usepackage{siunitx}
\usepackage{graphicx}
\usepackage{subcaption}
\usepackage{float}
\usepackage{makecell}
\usepackage{booktabs}
\usepackage{caption}
\usepackage{nccmath}
\usepackage{enumitem}
\usepackage{color}
\usepackage{hyperref}
\usepackage{threeparttable}
\def\tsc#1{\csdef{#1}{\textsc{\lowercase{#1}}\xspace}}
\tsc{WGM}
\tsc{QE}

\begin{document}
\let\WriteBookmarks\relax
\def\floatpagepagefraction{1}
\def\textpagefraction{.001}
 \newcommand{\red}[1]{{\color{red}\bf{#1}}}

\shorttitle{Estimation of fetal dose during head and neck radiotherapy}    

\shortauthors{Golaboska, E.;  Barandovski, L.; Lukarski, D.}  

\title [mode = title]{Estimation of fetal dose during head and neck radiotherapy: Comparing IMRT and VMAT techniques for Clinac iX and Halcyon radiation units}  



%
\author[1]{Elena Golaboska}[type=editor]





\affiliation[1]{organization={City General Hospital 8th September},
            addressline={Pariska b.b.}, 
            city={Skopje},
            postcode={1000}, 
            country={Macedonia}}
\author[2]{Lambe Barandovski}





\affiliation[2]{organization={Faculty of Natural Sciences and Mathematics, Ss Cyril and Methodius University},
            addressline={Arhimedova 3}, 
            city={Skopje},
            postcode={1000}, 
            country={Macedonia}}

\author[3, 4]{Dushko Lukarski}
\cormark[1]


\ead{dushko.lukarski@medf.ukim.edu.mk}



\affiliation[3]{organization={University Clinic for Radiotherapy and Oncology},
            addressline={Majka Tereza 17}, 
            city={Skopje},
            postcode={1000}, 
            country={Macedonia}}
            
\affiliation[4]{organization={Faculty of Medicine, Ss Cyril and Methodius University},
            addressline={Majka Tereza 17}, 
            city={Skopje},
            postcode={1000}, 
            country={Macedonia}}

\cortext[1]{Corresponding author}



\begin{abstract}
\indent Purpose: Fetal radiation exposure during radiotherapy presents a critical challenge, particularly in treating pregnant patients with head and neck malignancies. This study aims to contribute to a greater understanding of fetal dose during head and neck radiotherapy by examining how machine type, delivery technique, and fractionation strategy influence fetal exposure.

Methods: A custom composite phantom representing a patient at 25 weeks of pregnancy was constructed by integrating the Steev, IMRT Thorax, and RW3 Slab phantoms. A Farmer chamber was positioned at multiple fetal locations to measure radiation doses during head and neck radiotherapy. Treatment plans were developed for two linear accelerators (Varian Clinac iX and Varian Halcyon) using two delivery techniques - static gantry Intensity Modulated Radiotherapy (IMRT) and Volumetric Modulated Arc Therapy (VMAT) - and two fractionation schemes: sequential (SEQ) and simultaneous integrated boost (SIB).

Results: VMAT significantly reduced fetal dose compared with IMRT on the Clinac iX, achieving dose reductions of 39.4–51.7\%. The VMAT delivered on the Halcyon further reduced exposure by 20.9–38.1\% relative to the iX, despite higher monitor units and MVCBCT imaging. On Halcyon, SIB planning decreased the fetal dose by 12.8–21.4\% compared to SEQ.

Conclusions: Fetal dose during radiotherapy is strongly influenced by machine design, delivery technique, and fractionation scheme. The lowest fetal exposures were achieved using VMAT on the Halcyon platform with SIB fractionation. Optimizing these parameters, along with careful planning, can meaningfully minimize fetal radiation during the treatment of pregnant patients.
\nocite{*} 
\end{abstract}


\begin{highlights}
\item Fetal dose measurements were performed in a phantom using a head and neck plan.
\item VMAT reduced fetal dose compared with IMRT on the Clinac iX.
\item VMAT on the Halcyon further reduced fetal dose compared with VMAT on the Clinac iX.
\item The SIB technique on the Halcyon provided better fetal protection than SEQ technique.
\end{highlights}


\maketitle

\section{Introduction}\label{}
\indent Radiotherapy is one of the main treatment modalities for cancer, using ionizing radiation to destroy malignant tumor cells. Ionizing radiation can also damage healthy tissue, increasing the risk of secondary malignancies and other harmful effects. This issue becomes particularly important in pregnant patients, where protecting the developing fetus must be balanced with providing effective cancer treatment. The estimated incidence of cancer during pregnancy is approximately 1 in 1000 pregnancies, and in many cases radiotherapy remains an essential component of treatment~\cite{1,2}. Although brain and head-and-neck cancers are not the most common malignancies in this population~\cite{3,4}, the role of radiotherapy in treatment of these tumors warrants additional attention ~\cite{5,6,7}. Despite the anatomical distance from the uterus, radiation delivered to these regions can still produce measurable fetal exposure. 
The main contributors to the out-of-field (OOF) dose reaching the fetus include leakage radiation from the linear accelerator head, scatter radiation from beam modifiers and collimators, and internal scatter within the patient’s body caused by photon interactions with tissue~\cite{8}. For photon energies above 10 MV, an additional component arises from photoneutron production, where high-energy photons interact with high-atomic-number materials in the treatment head. These neutrons have high relative biological effectiveness and may contribute significantly to fetal dose.

\indent Although fetal exposure in such cases is usually low and decreases with increasing distance from the treatment field, potential risks remain. Stovall et al.~\cite{9} reported that deterministic effects are unlikely below 0.1 Gy, whereas higher doses increase the risk of developmental abnormalities. The risk also strongly depends on gestational age at the time of irradiation. The International Commission on Radiological Protection (ICRP) recommends 100 mGy as a conservative reference value for fetal exposure requiring careful assessment~\cite{10}. This limit accounts for uncertainties in biological response and variability in fetal sensitivity during gestation. Severe developmental outcomes are typically associated with doses above 200–250 mGy. However, recent studies suggest these reference values may be too conservative. For example, Van Assche et al.~\cite{11} followed 43 children exposed prenatally to radiotherapy and found no additional neurocognitive, psychosocial, or physical abnormalities compared with control groups, although larger studies are needed to confirm these findings. 

\indent Several factors influence fetal exposure during radiotherapy, including treatment modality, linear accelerator design, and beam configuration. Modern techniques such as intensity-modulated radiotherapy (IMRT) and volumetric modulated arc therapy (VMAT) allow precise dose shaping but often require more monitor units, which increase head leakage and collimator scatter compared with conventional radiotherapy~\cite{12}. Many studies report lower out-of-field doses with VMAT compared to IMRT~\cite{13,14,15}, although opposite findings have also been reported~\cite{16}.

\indent Additional parameters, such as flattening filter removal and the use of fetal shielding, can further influence out-of-field dose levels~\cite{17,18,14}. Evidence also suggests that simultaneous integrated boost (SIB) fractionation may reduce out-of-field doses compared to sequential boost approaches~\cite{19}. 

\indent Despite these advances, the combined impact of treatment technique, linear accelerator design, and fractionation scheme on fetal dose during head-and-neck radiotherapy remains insufficiently studied, particularly with newer systems such as Halcyon, which uses flattening-filter-free beams and a jawless design. This study therefore compares VMAT and IMRT delivery techniques, the Clinac iX and Halcyon platforms, and SIB versus sequential boost approaches to determine which combination minimizes fetal dose. The analysis also includes the contribution from pre-treatment imaging, which is often overlooked despite its measurable dose contribution~\cite{20,21,22}. 
\\ \indent Accurate fetal dose assessment requires reliable measurement methods. Anthropomorphic phantoms and ionization chamber measurements are considered the gold standard when direct patient measurements are not possible. Previous studies have demonstrated the usefulness of pregnancy phantoms constructed using advanced techniques such as multi-material 3D printing, showing good agreement between measured and simulated organ doses~\cite{23,24}. Because treatment planning systems tend to underestimate out-of-field doses, particularly at large distances from the field edge~\cite{25,26}, direct measurements or Monte Carlo simulations~\cite{27} are essential for accurate evaluation. In this study, fetal dose is assessed using a five-month-pregnant phantom during laryngeal radiotherapy, allowing comparison of treatment techniques and platforms to identify strategies for minimizing fetal exposure.

\section{Materials and Methods}\label{}
\subsection{Phantom}
\indent Due to the absence of a dedicated phantom representing a pregnant patient in our institution, a custom phantom system was constructed to approximate the anatomy of a 25-week-pregnant patient, following the approach of Kunert et al.~\cite{24}. The setup (Fig. 1) combined three plastic phantoms: the anthropomorphic STEEV~\cite{28} and IMRT Thorax~\cite{29} phantoms from Sun Nuclear Corporation and the RW3 Slab phantom from PTW Freiburg GmbH~\cite{30}.

\indent The entire 36 cm length of the STEEV phantom represented the head and neck region and upper torso including the shoulders. This section was connected to the IMRT Thorax phantom using three of its 1 cm elliptical plates. Because the Thorax phantom measurement plugs protrude 1 cm, a gap to the next phantom section was created. To eliminate this gap and maintain tissue-equivalent continuity, an elliptically shaped bolus matching the thorax geometry was added. Indentations were made in the bolus to accommodate the plugs, resulting in a smooth outer surface. The combined thorax segment (plates, bulk section, and bolus) measured 19 cm.

\indent The abdominal region was simulated using 30 RW3 plates (1 cm thick), stacked on two horizontal plates, forming a cuboid phantom of 30 × 30 × 32 cm$^3$. Two RW3 plates could be replaced with an adapter plate designed to hold a Farmer ionization chamber.

\indent The final phantom assembly had a total length of 85 cm, consisting of 36 cm from the STEEV phantom, 19 cm from the thorax segment, and 30 cm from the RW3 plates, as illustrated in Fig. 1.

\vspace{1em}
\begin{minipage}{\linewidth}
  \includegraphics[width=0.9\textwidth]{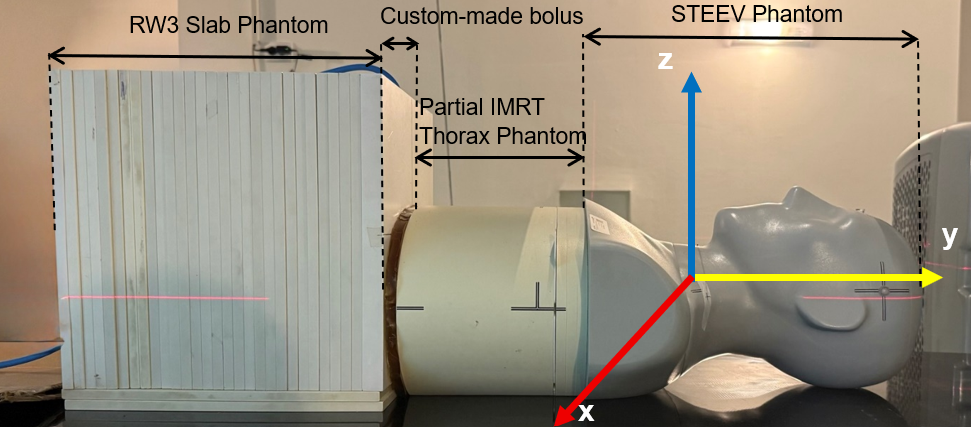}
  \captionof{figure}{Composite phantom with labeled individual components.}
  \label{fig:Figure_1}
\end{minipage}

\subsection{Radiotherapy Machines and Techniques}\label{}
\
\indent The phantom described previously was used to simulate a pregnant patient undergoing laryngeal radiotherapy. It was positioned using the head alignment marks on the STEEV phantom and scanned with the departmental CT simulator in a head-first supine position. Four treatment plans were generated on the two linear accelerators available in the department (Varian Clinac iX and Varian Halcyon), using the Eclipse treatment planning system (version 16.1)~\cite{31}. The treatment isocenter was placed at the center of the Planning Target Volume (PTV) and defined as the origin (0,0,0) of the coordinate system used to determine measurement points (Fig. 1). The x-axis was oriented from right to left, the y-axis along the caudo-cranial direction, and the z-axis along the posterior-anterior direction.

\indent In laryngeal radiotherapy, the PTV is typically divided into low-risk (PTV\_LR) and high-risk (PTV\_HR) subvolumes. PTV\_LR includes the primary tumor and relevant lymph nodes, while PTV\_HR contains only the primary tumor. In this case, their volumes were 847.7 cm$^3$ (PTV\_LR) and 282.3 cm$^3$ (PTV\_HR), with the caudal end of PTV\_HR located 1.25 cm above the caudal end of PTV\_LR. The prescribed doses were 50 Gy (2 Gy × 25 fractions) to PTV\_LR and 70 Gy (2 Gy × 35 fractions) to PTV\_HR. \\ 
\indent Two delivery techniques were evaluated: static gantry Intensity-Modulated Radiation Therapy (IMRT) and Volumetric Modulated Arc Therapy (VMAT). Two fractionation approaches were applied: sequential boost (SEQ) and simultaneous integrated boost (SIB). The IMRT plan consisted of seven coplanar fields (gantry angles: 0°, 50°, 100°, 150°, 210°, 260°, and 310°). VMAT plans used three full arcs (two counter-clockwise and one clockwise). In all cases, the delivery technique was based on the sliding window approach. Plan parameters are summarized in Table 1, while the IMRT field arrangement and VMAT arcs are illustrated in Fig. 2.

\indent Four treatment plans were analyzed:
(1) IMRT on Clinac iX with SEQ,
(2) VMAT on Clinac iX with SEQ,
(3) VMAT on Halcyon with SEQ (two sub-plans SEQ\_LR and SEQ\_HR),
(4) VMAT on Halcyon with SIB.
\\ 
\indent For the SIB plan, the biologically effective dose (BED) of the SEQ plans was first calculated. Tumor-specific biological parameters were then used to determine the equivalent SIB fractionation, resulting in prescriptions of 54 Gy to PTV\_LR (1.8 Gy × 30 fractions) and 66 Gy to PTV\_HR (2.2 Gy × 30 fractions).\\

{
\centering
\begin{minipage}[t]{0.48\textwidth}
\centering
\includegraphics[width=\linewidth]{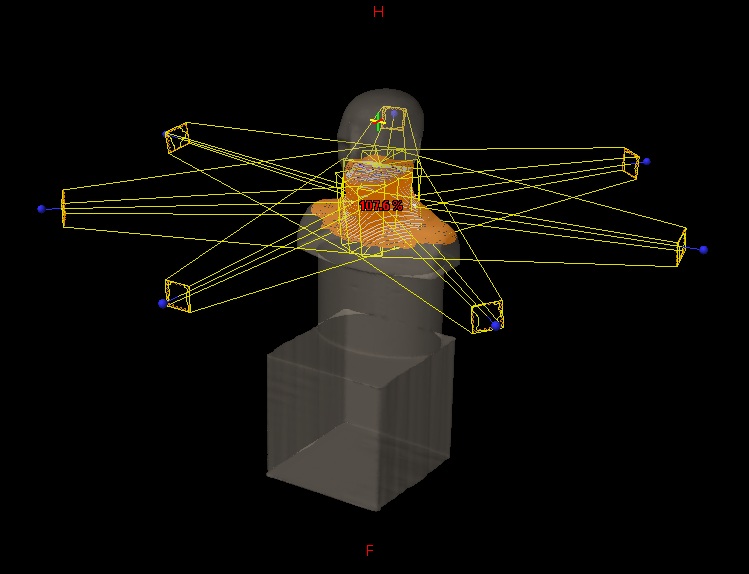}
\small (a) The IMRT plan and beams arrangement
\end{minipage}
\hfill
\begin{minipage}[t]{0.48\textwidth}
\centering
\includegraphics[width=\linewidth]{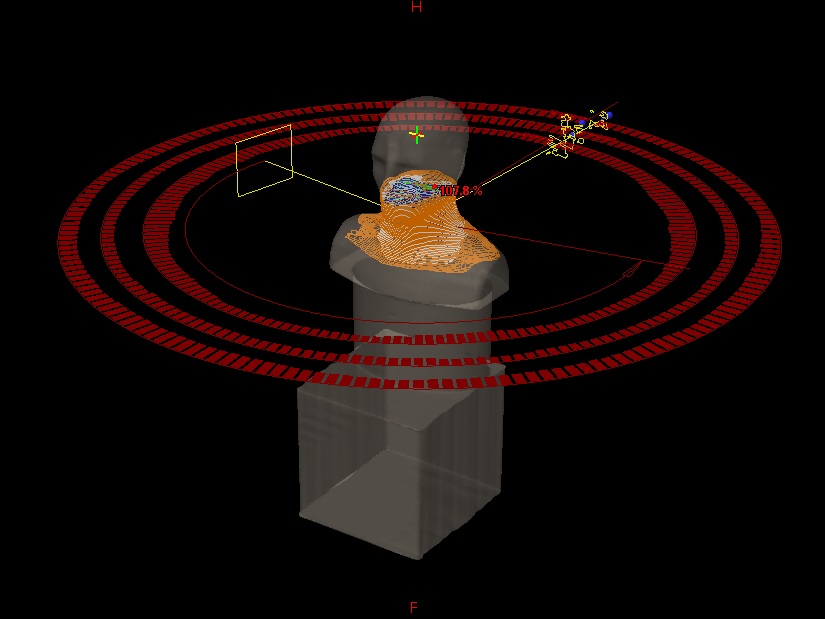}
\small (b) A VMAT plan and arcs arrangement
\end{minipage}

\captionof{figure}{Model view representation of the IMRT treatment fields and VMAT treatment arcs.}
\label{fig:comparison} }
\vspace{1em} 

\indent The photon beam energy was 6 MV for the Clinac iX and 6 MV FFF for the Halcyon. Dose calculations were performed using the Anisotropic Analytical Algorithm (AAA) for the Clinac iX and Acuros XB for the Halcyon, both implemented in Eclipse v16.1.0~\cite{31}. 

\vspace{1em}
{
\captionof{table} {Details of the treatment plans used for the fetal dose evaluations.} 
\label{tab:plan preparation}
\setlength{\tabcolsep}{3pt}
\renewcommand{\arraystretch}{0.9}
\resizebox{\textwidth}{!}{

\begin{tabular}{lccccccccc}
\toprule
\textbf{Technique} &
\textbf{Plan} &
\textbf{Energy (MV)} &
\textbf{Gantry angle ($^\circ$)} & 
\textbf{Collimator angle ($^\circ$)} &
\textbf{Fractions} &
\textbf{Prescribed dose (Gy)} &
\textbf{Total MU} &
\textbf{MU/Gy}\\ 
\midrule

\textbf{Clinac iX} & & & & & & & & \\
\hspace{1em} IMRT & SEQ\_LR & 6 & 0/50/100/150/210/260/310 & 0/5/10/5/5/350/350 & 25 & 50 & 1700 & 850 \\ 

\hspace{1em} VMAT & SEQ\_LR & 6 & 179 - 181 & 15 & 25 & 50 & 573 & 286.5 \\ 
 &  &  & 181 - 179  & 345 & & & & \\ 
 &  &  & 179 - 181  & 20 & & & & \\ 

\textbf{Halcyon} & & & & & & & & \\

\hspace{1em} VMAT & SEQ\_LR & 6 FFF & 179 - 181  & 15 & 25 & 50 & 758 & 379 \\ 
 &  &  & 181 - 179  & 345 & & & & \\ 
 &  &  & 179 - 181  & 20 & & & & \\ 

 & SEQ\_HR & 6 FFF & 179 - 181  & 15 & 10 & 20 & 495 & 247.5 \\ 
 &  &  & 181 - 179  & 345 & & & & \\ 
 &  &  & 179 - 181  & 20 & & & & \\ 

\hspace{1em} VMAT & SIB & 6 FFF & 179 - 181 & 15 & 30 & 54 / 60 & 610 & 338.9 / 277.3 \\ 
 &  &  & 181 - 179  & 345 & & & & \\ 
 &  &  & 179 - 181  & 20 & & & & \\ 

\bottomrule
\end{tabular}
}}

\subsection{Imaging techniques}
\indent The Halcyon unit at the clinic is equipped only with a megavoltage (MV) imager, and patient positioning is performed using MV cone-beam CT (MV\_CBCT). The Eclipse TPS accounts for the imaging dose by adding 10 MU per fraction from MV\_CBCT acquisition; therefore, the total MU reported in Table 1 include the imaging MU.

\indent For the Clinac iX, imaging was performed using kilovoltage cone-beam CT (kV\_CBCT) with the On-Board Imager (OBI) system. Two head-and-neck protocols available in the clinic were evaluated: Standard-dose (100 kV, 20 mA, 20 ms) and High-dose (100 kV, 80 mA, 20 ms). Both protocols used an acquisition angle of 200° and symmetric jaw openings of 27.2 × 20.6 cm$^2$.

\indent For MV-CBCT on the Halcyon, the High Quality mode was used, delivering 10 MU with an acquisition angle of 200° and a field size of 28.6 × 26 cm$^2$.

\indent To evaluate the contribution of imaging dose during daily positioning, additional measurements were performed using the same phantom and dosimetry system. CBCT dose was measured only along the cranio–caudal axis, at the same points used for the treatment plan measurements. \\

\subsection{Dosimetric measurements}\label{}

All measurements were performed using a PTW Farmer 0.6 \si{cm^3} ionization chamber, model 30010, connected to a UNIDOSE Romeo electrometer, also from PTW~\cite{32}. The chamber was calibrated in terms of absorbed dose to water at a Secondary Standard Dosimetry Laboratory (SSDL) using a Co-60 reference beam. The overall uncertainty of the dose measurements was evaluated by combining Type A (statistical) and Type B (systematic) components using the root-sum-square method. The individual contributions are summarized in Table 2, along with brief descriptions of their estimation.
\\ \indent For the kV-CBCT measurements, an additional uncertainty component was included to account for the energy dependence of the Farmer ionization chamber. A conservative value of 7\% was adopted based on published data, reflecting the well-established limitations of Farmer-type chambers at low photon energies.\\
{
\captionof{table} {Estimated uncertainty budget for dose measurements using a Farmer ionization chamber.}
\setlength{\tabcolsep}{4pt}
\begin{tabular}{lccc}
\hline
Uncertainty component & Type & Relative uncertainty (\%) (k=1) & Estimation description \\
\hline
Calibration coefficient N\_{D,w} & B & 0.6 & From IAEA TRS-398 ~\cite{33}\\
Beam quality correction k\_{Q} & B & 0.55 & From calibration certificate (1.1\%, k=2)\\
Electrometer calibration & B & 0.25 & From calibration certificate \\
Polarity & B & 0.12 & From calibration certificate\\
Beam output stability & B & 0.5 & From daily QA measurements\\
Positioning & B & 1.5 & From uncertainty in detector placement\\ 
& & & and dose gradient\\
Repeatability & A & 2.5 & Standard deviation of repeated readings\\
Temperature-pressure correction & B & 0.2 & Based on environmental monitoring accuracy\\
\hline
\textbf{Combined uncertainty (MV)} &  & \textbf{3.1} & \\
\hline
Energy dependence & B & 7.0 & Literature-based estimate \\
(kV-CBCT) & & &for low-energy response\\
\hline
\textbf{Combined uncertainty} & & &\\
\textbf{(kV-CBCT)} &  & \textbf{7.7} & \\
\hline
\end{tabular}
} \\
\\ \indent Dose measurements were performed along three anatomical axes: cranio-caudal (C–C), anterior-posterior (A–P) and mediolateral using RW3 solid water phantom plates arranged in three configurations. Measurement points were defined relative to the coordinate system introduced in Section 2.2. The measurement coordinates and fixed parameters for each configuration are summarized in Table 3.
\\ \indent In the first configuration, two RW3 plates were placed horizontally, while the remaining 30 plates were arranged vertically to simulate the C-C axis of a pregnant patient. This setup enabled dose estimation at key fetal positions, namely the fetal legs, torso, and head. According to anatomical data for a 25-week pregnancy~\cite{24}, the fetal legs correspond approximately to $y=-34$ cm relative to the treatment isocenter, while the fetal head is located at approximately $y=-50$ cm. Intermediate measurements were performed every 2 cm between these positions.

\vspace{1em}
\begin{minipage}{\linewidth}     
  \includegraphics[width=0.9\textwidth]{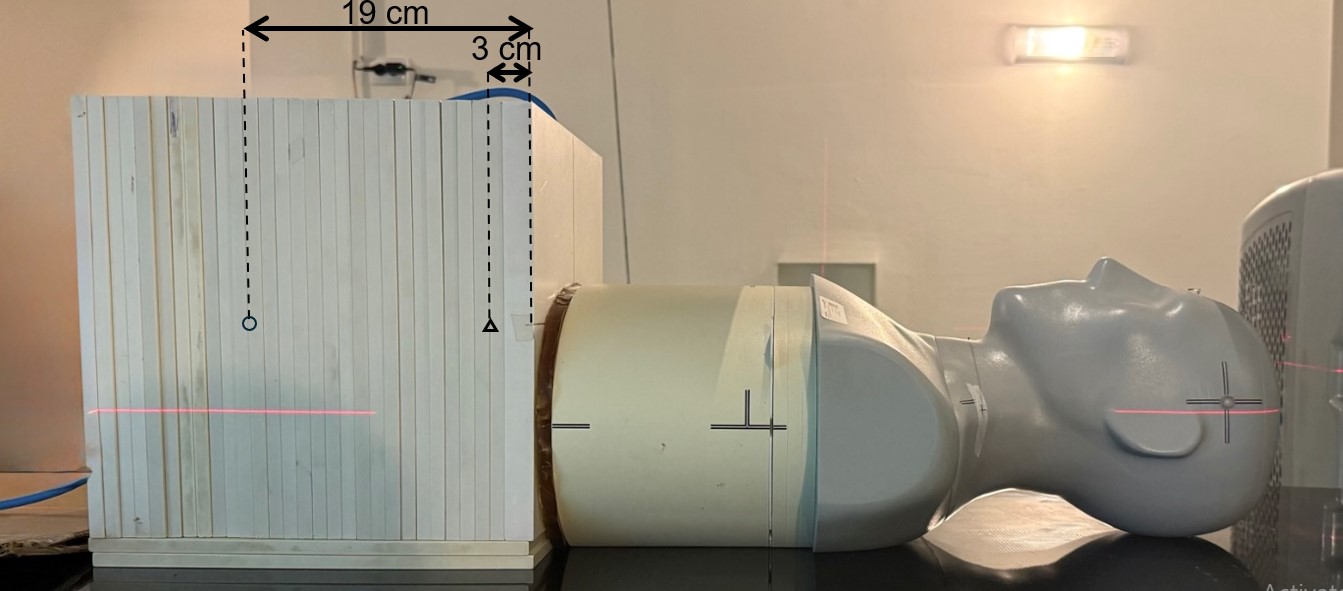}
  \captionof{figure} {The first configuration of the phantom, with 30 plates positioned vertically. The two end positions of the ionization chamber measurement are shown, which correspond to the fetal legs (triangle) and fetal head (circle).}
  \label{fig:Figure_2}
\end{minipage}
\vspace{1em}
\\ \indent In the second configuration, all RW3 plates were arranged horizontally to measure the dose distribution along the A-P axis. Based on anatomical data reported in the literature~\cite{24}, the posterior boundary of the fetal region corresponds to $z=1.5$ cm, while the anterior boundary corresponds to $z=17.5$ cm. Measurements were again performed every 2 cm between these positions. \\
\indent In the third configuration, two RW3 plates were placed horizontally, while the remaining 30 plates were arranged vertically to allow measurements along the mediolateral axis of the pregnant patient.\\
\indent To evaluate the contribution of imaging procedures to the fetal dose, additional measurements were also performed using the same phantom and dosimetry setup. \\
{ 

\captionof{table}{Measurement coordinates relative to the treatment isocenter.}
\setlength{\tabcolsep}{4pt}
\begin{tabular}{lcccc}
\hline
Axis & Coordinate range &  Step & Fixed coordinates & Configuration \\
\hline
Cranio–caudal (C–C) & $y=-34$ cm to & 2 cm & $x=0$ cm, & 2 RW3 plates horizontal \\
& $y=-50$ cm & &$z=6.5$ cm &  + 30 vertical \\
\\
Anterior–posterior (A–P) & $z=1.5$ cm to & 2 cm & $x=0$ cm, & all RW3 plates horizontal \\
& $z=17.5$ cm & & $y=-46$ cm & \\
\\ 
Mediolateral & $x=-8$ cm to & 2 cm & $y=-46$ cm, & 2 RW3 plates horizontal \\
& $x=+8$ cm & & $z=0$ cm & + 30 vertical \\
\hline
\end{tabular}
}
\\

\subsection{Data analysis}\label{}

In this study, we compared different radiation techniques, treatment units and methods. For each of the different comparisons, one value is designated as the reference value and the other as the paired value. In each of the tables in the Results section, the reference value is specified, and comparisons are performed by calculating the percentage difference between the two values using the following formula:
\begin{ceqn}
\[
 \Delta D_\% = \frac{|D_{ref} - D_{paired}|}{D_{ref}}\cdot100\%
\]
\end{ceqn} \\
\noindent where $D_{ref}$ is the dose taken as reference and $D_{paired}$ is the dose that is compared to the reference.

\indent All measured doses were first reported per treatment fraction. In order to estimate the total fetal dose during the entire radiotherapy course, the measured per-fraction dose values were then multiplied by the total number of fractions for the corresponding treatment scheme. Since different fractionation approaches were used in this study (SEQ and SIB), the total dose delivered to the fetus was calculated separately for each treatment plan according to its respective fractionation schedule. This allowed comparison of both per-fraction dose levels and cumulative dose over the full treatment course. The number of fractions and prescribed doses for each treatment plan are summarized in Table 1, which allows estimation of the total fetal dose for the different treatment techniques and delivery methods.
\\

\section{Results}
\subsection{\textit{IMRT versus VMAT on  Clinac iX}}

\indent Using the SEQ\_LR treatment plan, VMAT consistently reduced fetal dose compared with IMRT at all evaluated measurement positions on the Clinac iX (Fig. 4). The reduction was observed along both the cranio–caudal (C–C) and anterior–posterior (A–P) directions, with per-fraction dose reductions ranging from 39.4\% to 51.7\% and 43.3\% to 51.4\%, respectively.

The VMAT plan required 573 MU, compared with 1700 MU for the corresponding IMRT plan (Table 1).

\indent Along the C–C axis (Fig. 4a,c), the measured dose decreased progressively with increasing distance from the PTV edge for both delivery techniques. However, the dose decline was steeper for IMRT than for VMAT, resulting in progressively larger relative dose reductions in favour of VMAT as the measurement position moved farther from the treatment field. Consequently, the relative difference between the two techniques increased from 39.4\% at the closest measurement point to 51.7\% at the greatest distance, with a median reduction of 44.2\%.\\

{
\centering
\begin{minipage}[t]{0.48\textwidth}
\centering
\includegraphics[width=\linewidth]{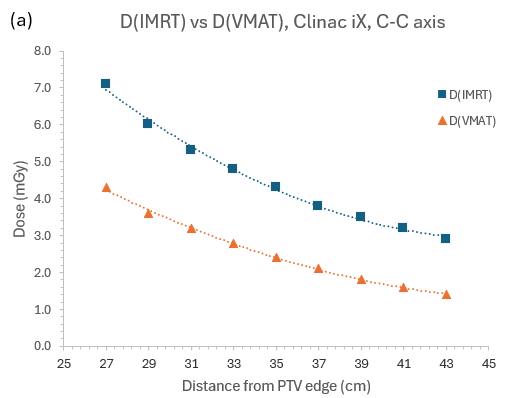}
\small
\end{minipage}
\hfill
\begin{minipage}[t]{0.48\textwidth}
\centering
\includegraphics[width=\linewidth]{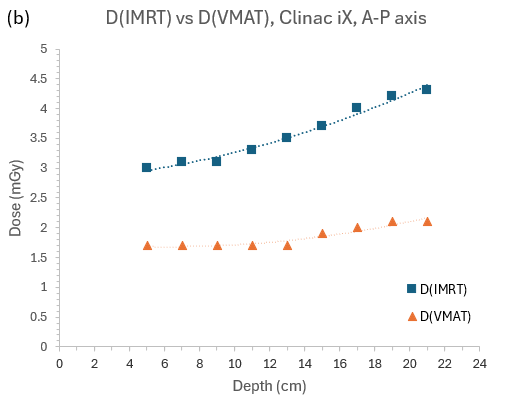}
\small
\end{minipage}
\hfill
\begin{minipage}[t]{0.48\textwidth}
\centering
\includegraphics[width=\linewidth]{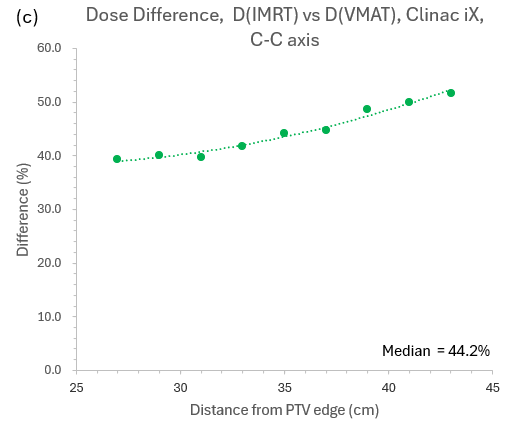}
\small
\end{minipage}
\hfill
\begin{minipage}[t]{0.48\textwidth}
\centering
\includegraphics[width=\linewidth]{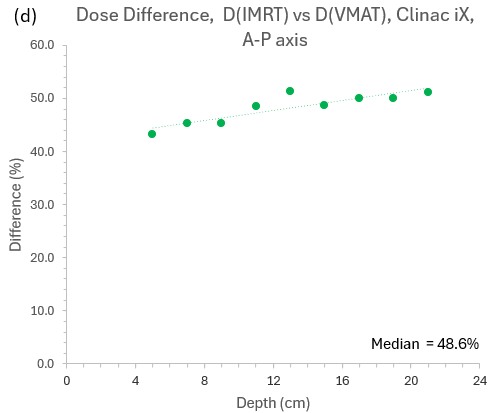}
\small
\end{minipage}

\captionof{figure}{
Comparison of measured fetal doses per fraction for IMRT and VMAT SEQ\_LR plans delivered using a Clinac iX linear accelerator. Percentage values indicate the relative difference between VMAT and IMRT doses, with IMRT used as the reference. (a) Measured dose along the cranio–caudal (C–C) axis as a function of distance from the PTV edge at a measurement depth of 15 cm. (b) Measured dose along the anterior–posterior (A–P) axis as a function of depth at a distance of 39 cm from PTV edge. (c) Corresponding percentage difference between VMAT and IMRT along the C–C axis. (d) Corresponding percentage difference between VMAT and IMRT along the A–P axis.}
\label{fig:comparison} }
\vspace{1em}

\indent A similar trend was observed along the A–P axis (Fig. 4b,d). IMRT exhibited a gradual increase in out-of-field dose with increasing measurement depth, whereas VMAT remained nearly constant over shallow and intermediate depths before showing only a slight increase beyond approximately 15 cm. As a result, the relative dose reduction achieved with VMAT remained consistently above 43\%, reaching 51.4\% at the largest depth, with a median reduction of 48.6\%.\\
\indent Across the evaluated measurement positions, VMAT delivered lower fetal doses than IMRT along both the cranio–caudal and anterior–posterior axes. Measurements performed along the mediolateral direction showed no consistent variation relative to the central position and are therefore presented in Appendix Table A.
\\

\subsection {\textit {Clinac iX versus Halcyon}}
\indent Using the SEQ\_LR treatment plan, Halcyon consistently delivered lower fetal doses than the Clinac iX at all evaluated measurement positions (Fig. 5). Along the cranio–caudal (C–C) axis, the per-fraction fetal dose was reduced by 20.9–35.7\%, while reductions of 23.5–38.1\% were observed along the anterior–posterior (A–P) axis. The corresponding median dose reductions were 28.6\% and 29.4\%, respectively. \\

\indent Along the C–C axis (Fig. 5a,c), fetal dose decreased with increasing distance from the PTV edge for both treatment systems. Halcyon consistently yielded lower doses than the Clinac iX across the entire measurement range, with the relative dose reduction increasing from 20.9\% at the closest measurement point to 35.7\% at the greatest distance from the PTV edge.\\
\indent A similar pattern was observed along the A–P axis (Fig. 5b,d). Fetal dose increased with measurement depth for both systems, although the increase was more pronounced for the Clinac iX. Consequently, the relative difference between the two systems increased with depth, reaching a maximum reduction of 38.1\% at the deepest measurement position.\\
\indent Despite requiring a higher number of monitor units (758 MU) than the corresponding Clinac iX plan (573 MU) (Table 1), the Halcyon system consistently delivered lower fetal doses at all evaluated measurement positions. 
Measurements performed along the mediolateral axis showed no consistent variation relative to the central measurement position and are therefore presented in Appendix Table A.\\

{
\centering
\begin{minipage}[t]{0.48\textwidth}
\centering
\includegraphics[width=\linewidth]{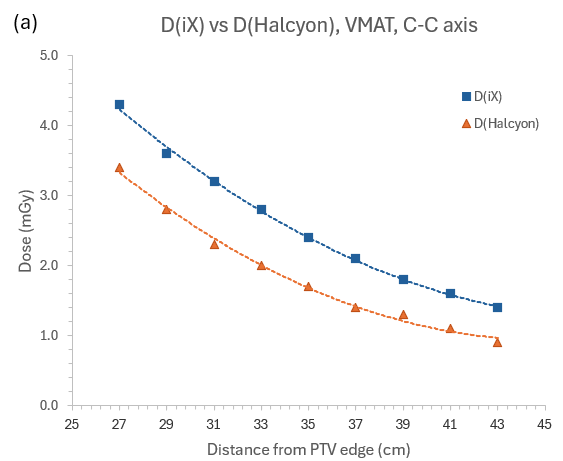}
\small
\end{minipage}
\hfill
\begin{minipage}[t]{0.48\textwidth}
\centering
\includegraphics[width=\linewidth]{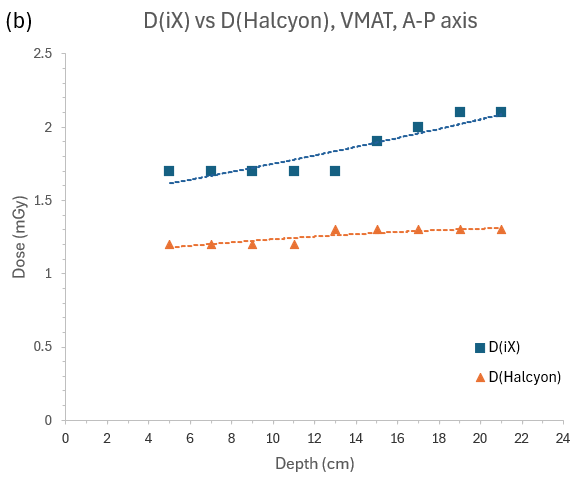}
\small
\end{minipage}
\hfill
\begin{minipage}[t]{0.48\textwidth}
\centering
\includegraphics[width=\linewidth]{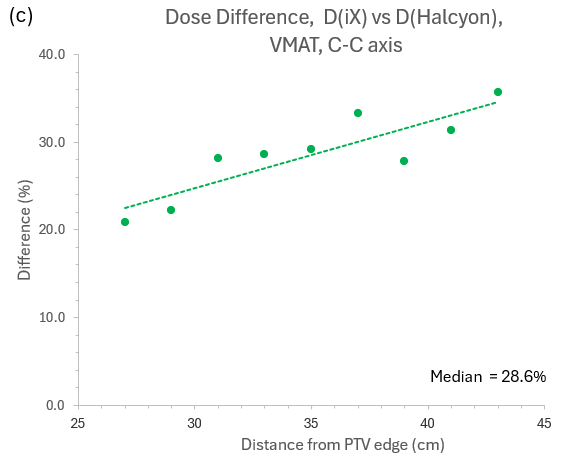}
\small
\end{minipage}
\hfill
\begin{minipage}[t]{0.48\textwidth}
\centering
\includegraphics[width=\linewidth]{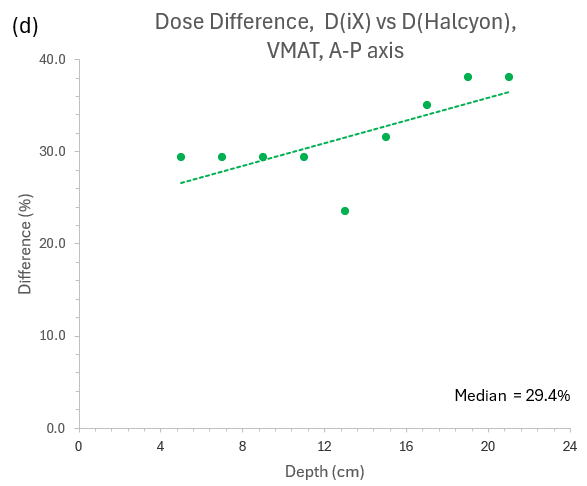}
\small
\end{minipage}

\captionof{figure}{Comparison of measured fetal doses per fraction for VMAT SEQ\_LR plans delivered using the Clinac iX and Halcyon linear accelerators. Percentage values indicate the relative difference between iX and Halcyon doses, with iX used as the reference. (a) Measured dose along the cranio–caudal (C–C) axis as a function of distance from the PTV edge at a measurement depth of 15 cm. (b) Measured dose along the anterior–posterior (A–P) axis as a function of depth at a distance of 39 cm from PTV edge. (c) Corresponding percentage difference between iX and Halcyon along the C–C axis. (d) Corresponding percentage difference between iX and Halcyon along the A–P axis.}
\label{fig:comparison} }
\vspace{1em}

\subsection{\textit {Contribution of imaging to fetal dose} }
\indent The fetal dose contribution from image-guided radiotherapy varied among the evaluated CBCT protocols (Fig. 6). The Clinac iX standard-dose kV-CBCT protocol produced the lowest doses, with values below the measurement threshold at all positions except the point closest to the treatment field. The high-dose kV-CBCT protocol resulted in slightly higher doses, whereas Halcyon MV-CBCT consistently produced the highest imaging doses across the evaluated measurement positions.\\
\indent For all imaging protocols, the measured dose decreased with increasing distance from the PTV edge.  \\
\indent Although imaging doses were substantially lower than those delivered during therapeutic irradiation, they contributed to the cumulative fetal dose and were therefore included in the total dose estimates presented in the following sections. \\

\vspace{1em}
\begin{center}
\begin{minipage}{\linewidth}     
\centering
  \includegraphics[width=0.45
\textwidth]{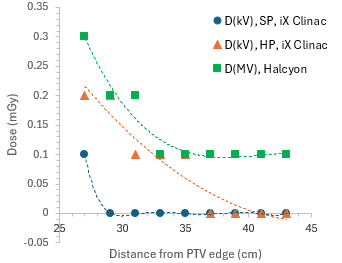}
  \captionof{figure} {Measured imaging dose as a function of distance from the field edge for the Clinac iX kV CBCT standard-dose protocol (SP), high-dose protocol (HP), and Halcyon MV CBCT}
  \label{fig:Figure_2}
\end{minipage}
\end{center}
\vspace{1em}

\subsection{\textit{SEQ versus SIB on Halcyon}}

\indent Using the Halcyon system, the SIB treatment plan resulted in lower estimated cumulative fetal doses than the complete SEQ treatment at all evaluated measurement positions (Fig. 7). The SEQ estimate included the SEQ\_LR plan followed by the SEQ\_HR plan over 35 fractions, whereas the SIB plan was delivered over 30 fractions. The corresponding relative dose differences are presented in Fig. 7b.\\
\indent Across all measurement positions, the SIB approach reduced the estimated cumulative fetal dose by 12.8–21.4\% compared with SEQ. When daily MV-CBCT imaging was included, the median reduction in favour of SIB was 15.0\%.\\
\indent Daily MV-CBCT imaging increased the cumulative fetal dose for both fractionation schemes (Fig. 7a). At the measurement position closest to the PTV edge, the estimated dose increased from 103.0 mGy to 113.5 mGy for SEQ and from 90.0 mGy to 99.0 mGy for SIB. At the most distant measurement position, the corresponding doses increased from 27.5 mGy to 31.0 mGy for SEQ and from 24.0 mGy to 27.0 mGy for SIB. \\
\indent Despite the additional contribution from daily imaging, SIB consistently produced lower cumulative fetal doses than SEQ throughout the evaluated distance range. The relative dose reduction varied with measurement position, reaching its maximum at approximately 40 cm from the PTV edge before decreasing at greater distances (Fig. 7b).
\indent The per-fraction measurements for the SEQ\_LR, SEQ\_HR, and SIB plans used to calculate the cumulative fetal doses are summarized in Table 4.

{\captionof{table}{Measured fetal doses per fraction for SEQ\_LR, SEQ\_HR, and SIB treatment plans as a function of distance from the PTV edge for the Halcyon unit}
\setlength{\tabcolsep}{4pt} 
\begin{center}
\begin{threeparttable}
\begin{tabular}{cccccccccc}
\toprule
 Distance from PTV edge (cm) & 27 & 29 & 31 & 33 & 35 & 37 & 39 & 41 & 43 \\
\midrule
$D_{SEQ50}$ (mGy) & 3.4 & 2.8 & 2.3 & 2.0 & 1.7 & 1.4 & 1.3 & 1.1 & 0.9 \\
$D_{SEQ70}$ (mGy) & 1.8 & 1.6 & 1.2 & 1.0 & 0.8 & 0.7 & 0.6 & 0.6 & 0.5 \\
$D_{SIB}$ (mGy)   & 3.0 & 2.5 & 2.0 & 1.7 & 1.4 & 1.1 & 1.0 & 0.9 & 0.8 \\
\bottomrule
\end{tabular}
\end{threeparttable}
\end{center}
}
\vspace{1em}
{
\centering
\begin{minipage}[t]{0.40\textwidth}
\centering
\includegraphics[width=\linewidth]{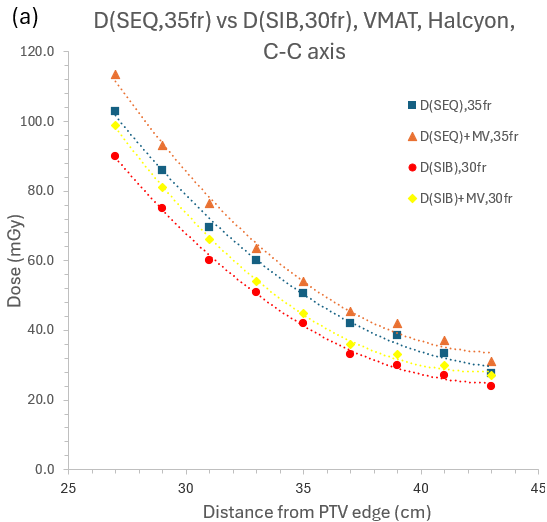}
\small 
\end{minipage}
\hfill
\begin{minipage}[t]{0.48\textwidth}
\centering
\includegraphics[width=\linewidth]{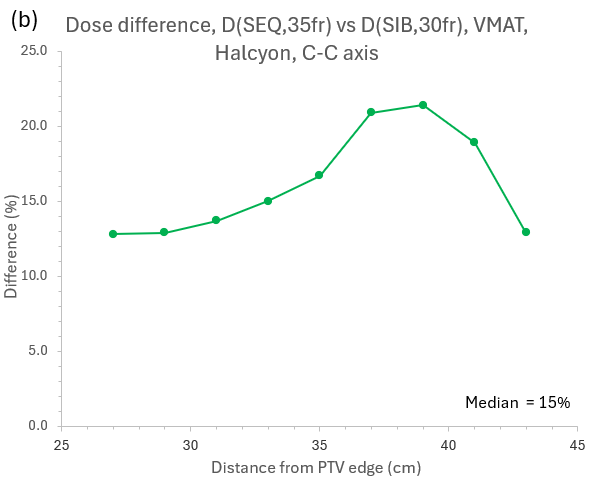}
\small 
\end{minipage}

\captionof{figure}{Comparison of estimated fetal dose between the complete sequential treatment (SEQ, 35 fractions) and the simultaneous integrated boost plan (SIB, 30 fractions) delivered using VMAT on the Halcyon along the C-C axis. (a) Estimated dose versus distance from the PTV edge along the C–C axis at 15 cm depth. SEQ and SIB plans are shown with and without daily MV CBCT imaging. Dotted lines represent fitted trends. (b) Relative difference in estimated dose between the SIB plan and the complete SEQ treatment as a function of distance from the PTV edge along the C–C axis at a depth of 15 cm.}
\label{fig:comparison} }
\vspace{1em}

\vspace{1em}
\subsection{\textit{Estimated fetal doses from different techniques}}

The estimated cumulative fetal dose differed considerably among the evaluated treatment strategies (Table 5). A conservative approach was adopted by using the maximum measured dose, which corresponded to the fetal legs at a distance of 27 cm from the PTV edge and a depth of 15 cm. The estimated fetal dose ranged from 99.0 mGy for Halcyon VMAT with SIB to 240.0 mGy for Clinac iX IMRT with SEQ.\\
\indent Clinac iX IMRT with SEQ produced the highest estimated fetal dose (240.0 mGy), followed by Clinac iX VMAT with SEQ (146.0 mGy) and Halcyon VMAT with SEQ (113.5 mGy). Halcyon VMAT with SIB resulted in the lowest estimated fetal dose (99.0 mGy). \\
\indent The estimates included the contribution from daily image guidance. For Clinac iX, the standard-dose kV-CBCT protocol was used, whereas MV-CBCT was included for Halcyon.

{
\captionof{table}{Conservative estimate of the fetal dose for the different techniques including imaging dose}
\label{tab:doses}
\begin{center}
\begin{threeparttable}
\begin{tabular}{cccc}
\toprule
\makecell {Radiation device}  & 
\makecell {Treatment technique}  &
\makecell{Boost technique}  & 
\makecell {Estimated dose (mGy)} \\ 
\midrule
iX & IMRT & SEQ  & 240.0  \\ 
iX & VMAT & SEQ  & 146.0  \\ 
Halcyon & VMAT & SEQ  & 113.5  \\ 
Halcyon & VMAT & SIB  & 99.0  \\ 
\bottomrule
\end{tabular}
\end{threeparttable}
\end{center} }
\vspace{1em}

\section{Discussion}\label{}

\indent Radiotherapy during pregnancy presents a unique clinical challenge because effective maternal treatment must be achieved while minimizing fetal radiation exposure. Although irradiation of head and neck malignancies results in relatively large distances between the treatment field and the fetus, out-of-field dose remains an important consideration when counseling patients and selecting treatment strategies. The present study demonstrates that fetal dose is strongly influenced by three treatment-related factors that can be optimized in clinical practice: the delivery technique, the linear accelerator design, and the fractionation approach. Among the evaluated strategies, VMAT delivered on the Halcyon platform with a simultaneous integrated boost (SIB) consistently produced the lowest fetal doses, highlighting the cumulative benefit of combining modern treatment delivery with efficient treatment planning.\\ 
\indent The comparison between IMRT and VMAT showed that delivery technique has a substantial impact on fetal exposure. VMAT reduced the median fetal dose by approximately 44\% along the cranio-caudal axis and 49\% along the anterior-posterior axis compared with IMRT on the Clinac iX. These findings are consistent with those reported by Woon et al.~\cite{14} and Jia et al.~\cite{13}, who also observed lower out-of-field doses with VMAT during head and neck irradiation. In contrast, Kang et al.~\cite{16} reported lower fetal doses with static gantry IMRT, illustrating that the relative performance of the two techniques may depend on treatment site, planning objectives, and plan optimization. Nevertheless, the present results support the broader evidence that monitor unit (MU) efficiency is a major determinant of out-of-field dose. Because leakage radiation becomes increasingly important with increasing distance from the treatment field, reducing the total number of delivered monitor units decreases the cumulative contribution of treatment head leakage to fetal exposure. This interpretation is supported by the work of Josipović et al.~\cite{34}, who demonstrated that substantial reductions in monitor units can lower fetal dose while maintaining clinically acceptable target coverage.\\
\indent The spatial dose distributions observed in this study further support the different mechanisms governing out-of-field dose. The more rapid decrease in IMRT dose with increasing distance from the treatment field reflects the directional nature of radiation delivered from a limited number of fixed gantry angles. In contrast, the continuous gantry rotation used in VMAT distributes leakage and scattered radiation over a wider range of angles, producing a more uniform dose distribution outside the treatment field. Similarly, the different depth dependences observed for IMRT and VMAT are consistent with varying contributions from patient scatter and treatment head leakage. Previous experimental measurements and Monte Carlo investigations have shown that patient scatter decreases rapidly with distance, whereas leakage radiation becomes the dominant component beyond approximately 25 cm from the field edge ~\cite{27,35,36}. The present measurements agree with these observations and emphasize that treatment delivery characteristics influence not only the magnitude of fetal dose but also its spatial distribution.\\
\indent Accelerator design and and beam configuration provided an additional reduction in fetal dose. For comparable VMAT treatments, Halcyon consistently delivered lower fetal doses than Clinac iX despite higher MUs and routine MV-CBCT image guidance, suggesting that accelerator characteristics and beam configuration can outweigh differences in MU alone. The reduced out-of-field likely reflects the combined effects of Halcyon’s ring-gantry architecture, enhanced treatment head shielding, dual-layer multileaf collimator design, elimination of secondary jaws, and 6 MV FFF beam, which may contribute to reduced leakage radiation and head scatter~\cite{37}. Importantly, the Halcyon used 6 MV FFF beams, whereas the Clinac iX used conventional flattened beams. Previous studies have shown substantial out-of-field dose reductions with FFF beams~\cite{17, 18, 27}, with Woon et al.~\cite{14} and Edouard et al.
~\cite{38} reporting reductions of approximately 40\%. Colnot et al.~\cite{39} and Rivais et al. ~\cite{40} also reported lower doses with Halcyon, the latter finding approximately 28\% lower fetal doses than with TrueBeam Edge despite both systems using FFF beams. Thus, the observed reduction likely reflects both accelerator-specific characteristics and FFF beam configuration.\\
\indent The comparison of fractionation strategies demonstrates that treatment planning decisions can also influence cumulative fetal dose. The SIB approach consistently produced lower fetal doses than sequential treatment on the Halcyon platform. Although both techniques achieve clinically acceptable target dose distributions, SIB requires fewer treatment fractions and fewer total monitor units, thereby reducing the cumulative contribution of leakage radiation over the entire treatment course. A similar reduction in out-of-field dose with SIB has been reported by Gauter-Fleckenstein et al. ~\cite{19}. These findings suggest that, when clinically appropriate, selecting a more MU-efficient treatment strategy can provide an additional reduction in fetal exposure beyond that achieved through machine selection alone.\\
\indent Image guidance represents another contributor to fetal dose that should be considered separately from treatment delivery. As expected, the Halcyon MV-CBCT protocol produced slightly higher imaging doses than the kV-CBCT protocol used on the Clinac iX. However, the magnitude of this difference was small compared with the reduction achieved during therapeutic irradiation, so the overall fetal dose remained lowest for the Halcyon VMAT treatments. The measured imaging doses and their decrease with distance agree with previous studies of both kV- and MV-based cone-beam CT systems ~\cite{20,21,22}, indicating that imaging contributes only a relatively small proportion of the total fetal dose for the treatment scenarios investigated.\\
\indent From a clinical perspective, the absolute fetal doses measured in this study remained low for all treatment strategies, although only the Halcyon VMAT-SIB combination resulted in cumulative doses below the frequently cited reference value of 0.1 Gy. This values provides a useful reference for comparing treatment approaches and should not be interpreted as a strict boundary for deterministic effects. The results therefore demonstrate that clinically meaningful reductions in fetal dose can be achieved through optimization of treatment technique and equipment without additional shielding. Further reductions in fetal exposure may be achieved through additional strategies, including optimization of the collimator angle and the use of fetal shielding, as demonstrated in previous studies~\cite{38,41,42}. While these approaches were not investigated in the present study, they may provide additional options for minimizing fetal dose when required. Although the present work focused on head and neck radiotherapy, where the fetus is located relatively far from the treatment field, the observed mechanisms are applicable to other treatment sites in which out-of-field dose is dominated by leakage radiation. Conversely, for anatomical sites closer to the uterus, such as the breast or thorax, additional dose reduction strategies would likely be required.\\
\indent Several limitations should be considered when interpreting these findings. The measurements were performed using a composite anthropomorphic phantom representing approximately 25 weeks of gestation and therefore cannot reproduce patient-specific anatomy, organ motion, tissue heterogeneity, or changes in fetal position during pregnancy. Consequently, the reported doses should be regarded as conservative estimates intended primarily for comparing treatment strategies rather than predicting individual patient exposure. In addition, dose measurements were performed using a Farmer-type ionization chamber. Although this detector is well established for megavoltage dosimetry and provides robust measurements of the therapeutic radiation beams, it is not specifically designed for low-energy kV CBCT dosimetry. As discussed in the Materials and Methods, an uncertainty budget was therefore established to quantify the additional uncertainty associated with the kV imaging measurements. While this limitation has only a minor impact on the comparison of the treatment techniques, it should be considered when interpreting the absolute imaging dose values. Furthermore, the investigation was limited to one gestational stage and one treatment site. Future studies incorporating computational phantoms, Monte Carlo simulations, or measurements across different stages of pregnancy would further improve the characterization of fetal dose during radiotherapy.\\
\indent Overall, this study demonstrates that fetal dose during head and neck radiotherapy is determined by the combined effects of treatment delivery technique, accelerator design, and treatment planning strategy. Rather than a single technological advance, it is the combination of VMAT delivery, the Halcyon platform, and an SIB regimen that provides the greatest reduction in fetal exposure. These findings provide quantitative evidence to support treatment planning decisions when radiotherapy is required during pregnancy and contribute to the growing body of evidence on minimizing out-of-field radiation while maintaining effective cancer treatment.\\
\section{Conclusion}\label{}
\indent This study quantified fetal dose during head and neck radiotherapy using measurements in a composite anthropomorphic phantom representing a patient at 25 weeks of gestation. By systematically comparing delivery technique (IMRT versus VMAT), linear accelerator design (Varian Clinac iX versus Halcyon), and fractionation strategy (sequential versus simultaneous integrated boost), the study demonstrates that fetal exposure is determined by the combined effects of treatment technology and planning approach.

VMAT consistently reduced fetal dose compared with IMRT, the Halcyon platform further decreased out-of-field dose relative to the Clinac iX, and the SIB regimen provided an additional reduction compared with sequential treatment. The lowest fetal doses were achieved by combining VMAT, Halcyon, and SIB, indicating that optimization of these treatment parameters can substantially reduce out-of-field fetal exposure without compromising the intended radiotherapy delivery.

Although the measured doses are specific to head and neck radiotherapy and to the investigated gestational stage, the findings provide quantitative evidence that can support treatment planning and risk assessment when radiotherapy is required during pregnancy. Careful selection of treatment technique, treatment unit, and fractionation strategy should therefore be considered an integral part of fetal dose optimization in clinical practice.

\section{Acknowledgments}\label{}
We acknowledge the valuable support and access to facilities and equipment from the
University Clinic for Radiotherapy and Oncology in Skopje, Macedonia. 
\\ \hspace*{2em} 

\section {Declaration of generative AI and AI-assisted technologies in the manuscript preparation process}

During the preparation of this work the authors used ChatGPT (OpenAI) in order to assist with language refinement and text condensation. After using this tool/service, the authors reviewed and edited the content as needed and take full responsibility for the content of the published article.

\printcredits


\bibliography{bibliography}

\newpage

\section*{Appendix}

Table A presents the doses measured along the mediolateral axis obtained during the delivery of the SEQ50 plan on the Clinac iX and Halcyon systems. On the Clinac iX both IMRT and VMAT plans were delivered.

\setcounter{table}{0}
\renewcommand{\thetable}{A}
\vspace{1em}
\begin{center}
\captionof{table} {Measured doses with IMRT and VMAT delivered on Clinac iX and VMAT delivered on Halcyon along the mediolateral axis with the SEQ50 plan. $D_{iX,IMRT}$ and $D_{iX, VMAT}$ denote the measured doses with the corresponding plans delivered on Clinac iX, while {$D_{Hal,VMAT}$} denotes the dose delivered on Halcyon.} 
\label{tab:doses}
\begin{tabular}{cccc}
\toprule
 & {\textbf{IMRT}} &  {\textbf{VMAT}} & \\ 
\makecell {Coordinates of \\ measurment point} &
\makecell{$D_{iX}$ \\ (mGy)} & 
\makecell{$D_{iX}$\\ (mGy)} & 
\makecell {$D_{Hal}$} \\ (mGy)  \\
\midrule
(-8; 46; 6.5) & 3.5 & 1.8 & 1.4 \\ 
(-6; 46; 6.5) & 3.5 & 1.8 & 1.3 \\
(-4; 46; 6.5) & 3.6 & 1.7 & 1.4 \\ 
(-2; 46; 6.5) & 3.6 & 1.8 & 1.4 \\
(0; 46; 6.5) & 3.5 & 1.8 & 1.3 \\ 
(2; 46; 6.5) & 3.4 & 1.7 & 1.4 \\
(4; 46; 6.5) & 3.5 & 1.7 & 1.4 \\ 
(6; 46; 6.5) & 3.4 & 1.7 & 1.3 \\
(8; 46; 6.5) & 3.7 & 1.9 & 1.5 \\ 
\bottomrule
\end{tabular}
\end{center}

\end{document}